\documentclass[pre, twocolumn, superscriptaddress, amsmath, amssymb, floatfix, preprintnumbers]{revtex4-2}
\usepackage[utf8]{inputenc} 
\usepackage[T1]{fontenc}
\usepackage{babel}
\usepackage{amsbsy}
\usepackage{amstext}
\usepackage{dcolumn}
\usepackage{color}
\usepackage{lipsum}

\usepackage{dsfont}
\usepackage{dirtytalk}
\usepackage{graphicx}
\usepackage{multirow}
\usepackage{setspace}
\usepackage[pdfusetitle, bookmarks=true,bookmarksnumbered=false,bookmarksopen=false, breaklinks=false,pdfborder={0 0 1},backref=false,colorlinks=false]{hyperref}
\hypersetup{colorlinks = true, linkcolor = blue, anchorcolor = blue, citecolor = blue, filecolor = blue, urlcolor = blue}

\newcommand{\orcidlink}[1]{\href{https://orcid.org/#1}{\includegraphics[width=10pt]{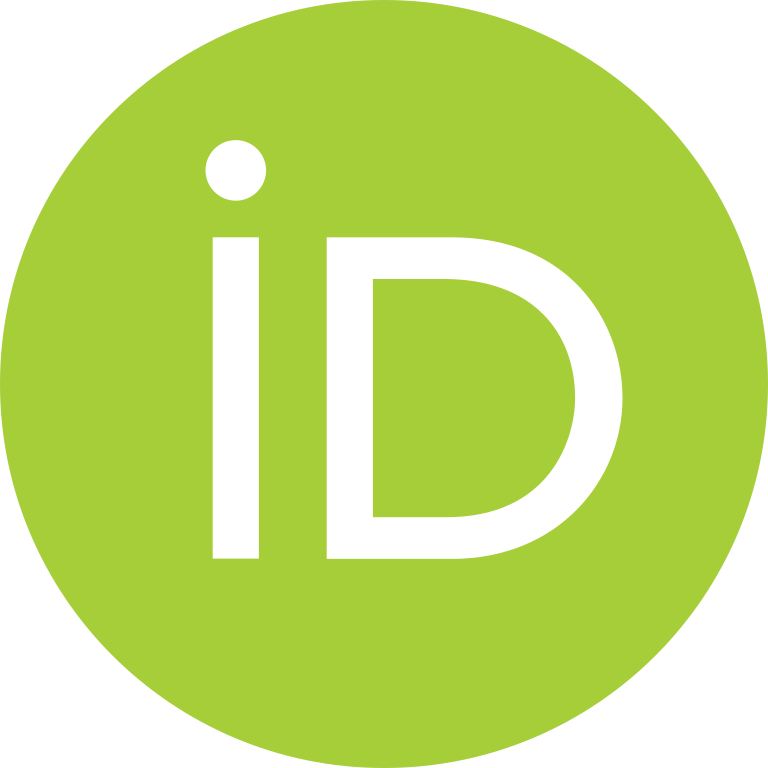}}}
 
\begin{document}



\title{Competing Glauber and KLS Dynamics in a Driven Antiferromagnetic Ising Model}

\author{R. A. Dumer \orcidlink{0000-0002-9032-111X}}
\email{rafaeldumer@fisica.ufmt.br}
\affiliation{Programa de Pós-Graduação em Física, Instituto de Física, Universidade Federal de Mato Grosso, Cuiabá, Brazil}
\affiliation{Department of Physics \& I3N, University of Aveiro, 3810-193 Aveiro, Portugal}

\author{M. Godoy \orcidlink{0000-0001-9122-6061}}
\email{mgodoy@fisica.ufmt.br}
\affiliation{Programa de Pós-Graduação em Física, Instituto de Física, Universidade Federal de Mato Grosso, Cuiabá, Brazil}

\author{J. F. F. Mendes \orcidlink{0000-0002-4707-5945}}
\email{jfmendes@ua.pt}
\affiliation{Department of Physics \& I3N, University of Aveiro, 3810-193 Aveiro, Portugal}

\begin{abstract}
Competing conservative and nonconservative dynamics can profoundly reshape nonequilibrium phase transitions, even when the underlying interactions remain unchanged. Here, we investigate the antiferromagnetic Ising model on a square lattice with competing Katz–Lebowitz–Spohn (KLS) and Glauber dynamics, mapping its phase diagram as a function of temperature, external drive, and competition probability. For purely KLS dynamics, our simulations reveal signatures of phase coexistence and susceptibility scaling consistent with first-order transitions, even without detectable hysteresis. Introducing Glauber spin flips progressively suppresses low-temperature metastability, reshapes the phase boundaries, and generates reentrant sequences between antiferromagnetically ordered and disordered phases. We identify tricritical points that separate first- and second-order transition regimes and show that metastable states depend sensitively on local spin configurations and initial conditions. Despite these pronounced changes in the phase diagram, finite-size scaling at selected continuous transitions yields critical-exponent ratios compatible with the two-dimensional equilibrium Ising universality class. Our results reveal how competing dynamical mechanisms can reorganize phase stability and transition order while preserving equilibrium-like critical behavior.
\end{abstract}

\maketitle

Nonequilibrium statistical mechanics is concerned with the collective behavior of many-body systems whose dynamics drive them away from thermal equilibrium. In contrast to equilibrium systems, for which the stationary state is described by the Boltzmann distribution and detailed balance provides a microscopic criterion for equilibrium \cite{gibbs1902}, nonequilibrium systems can sustain stationary states in the presence of persistent probability currents and entropy production \cite{Tang2024}. Such nonequilibrium steady states may arise from external driving \cite{bland2026}, particle or energy fluxes \cite{Cocciaglia2024}, coupling to reservoirs maintained at different temperatures or chemical potentials \cite{Giusfredi2024}, or the competition between distinct stochastic dynamical processes \cite{dumer2024}. These mechanisms break detailed balance and can generate stationary states with properties that have no direct equilibrium counterpart, including nonequilibrium phase transitions, spontaneous pattern formation, metastability, and novel collective behavior.

Kinetic lattice models provide a fruitful framework for investigating nonequilibrium phenomena, supplementing the equilibrium Hamiltonian with a stochastic rule that specifies the temporal evolution of the microscopic degrees of freedom. Among the most widely used examples are the kinetic Ising models introduced by Glauber \cite{Glauber1963} and Kawasaki \cite{Kawasaki1966a,Kawasaki1966b}. Glauber dynamics describes local single-spin-flip processes and does not conserve the total magnetization, whereas Kawasaki dynamics is based on the exchange of neighboring spins and therefore conserves the order parameter. These two dynamics were originally introduced to describe distinct relaxation mechanisms in magnetic systems and later became fundamental tools for studying dynamic critical phenomena and nonequilibrium statistical mechanics \cite{PRL1987,PRA1989,PRE2000,PRE1999,PRE2025}.

\begin{figure}
\begin{centering}
\begin{centering}
\includegraphics[scale=0.17]{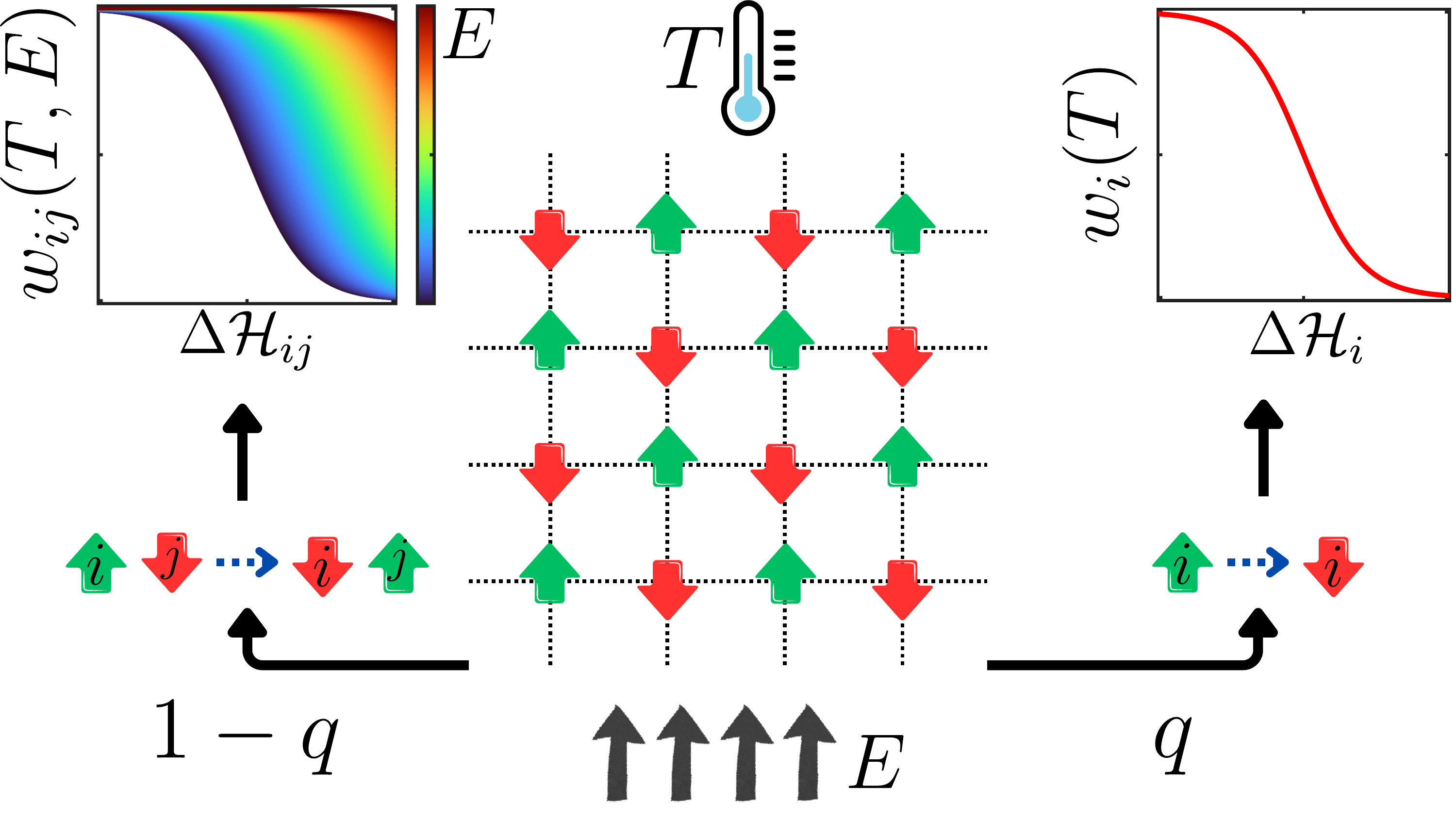}
\end{centering}
\caption{\textcolor{blue}{(Color online)} Schematic illustration of the antiferromagnetic Ising model on a square lattice coupled to a thermal environment at temperature $T$ and subjected to an external drive $E$. The dynamics result from the competition between two update mechanisms: a KLS-type two-spin exchange, selected with probability $1-q$, whose transition rate $w_{ij}$ is directly influenced by the drive $E$, and a Glauber-type single-spin flip, selected with probability $q$, whose transition rate $w_i$ depends only on the temperature $T$.}
\label{fig:schematic}
\end{centering}
\end{figure}

The importance of Kawasaki dynamics became especially evident in the study of driven diffusive systems, where particle exchanges are biased by an external field. The prototypical KLS model consists of an interacting lattice gas evolving through conservative particle exchanges in the presence of an external drive \cite{KLS1983,LeibowitzSpohn1984}. In the absence of the drive, the dynamics satisfies detailed balance and reproduces the corresponding equilibrium lattice-gas behavior, whereas a finite drive drives the system into a nonequilibrium stationary state characterized by a nonvanishing particle current. The KLS model therefore provides a paradigmatic example in which nonequilibrium behavior emerges solely from the dynamics, while the underlying interactions remain local. The nature of these interactions plays a crucial role in determining the driven system's stationary behavior. For attractive interactions, the external drive enhances the tendency toward density ordering and phase separation \cite{PTCP1995,daquila2012,KLS1991}, whereas for repulsive interactions, the drive suppresses antiferromagnetic ordering \cite{PRL1989,PRA1990,PRB1993}. The latter case is particularly interesting because, at sufficiently low temperatures and large drive strengths, the system exhibits a metastable regime whose behavior depends on the initial state. This metastability is progressively reduced as the drive strength decreases or the temperature increases, eventually disappearing near a possible tricritical point.

While Kawasaki dynamics describes conservative diffusive processes, Glauber dynamics provides a complementary mechanism through which the local state of the system can change without conserving the order parameter \cite{Glauber1963}. In a broader reaction--diffusion framework, such nonconservative dynamics can be interpreted as a reactive channel that allows particles or local states to be created, annihilated, or transformed. The combination of distinct stochastic mechanisms therefore provides a natural route for constructing nonequilibrium stationary states \cite{PRLmasi1985,PRLgarrido1989,PRAgarrido1989,DICKMAN1987463}. In competing-dynamics models, the two processes are coupled at the microscopic level in such a way that the Glauber dynamics typically drives the system toward thermal equilibrium through contact with a heat reservoir, whereas the Kawasaki channel can act as a diffusive process associated with an external source of energy or particle flux, selectively favoring higher-energy states, thereby injecting energy into the system and breaking detailed balance \cite{PRL1987,PRA1989,PRE2000,PRE1999,PRE2025}. Despite extensive study of nonequilibrium systems with competing dynamical mechanisms, an important question remains: what are the effects of introducing a nonconservative reactive process into a system whose original dynamics are purely conservative, diffusive, and driven? In particular, it remains unclear how the critical properties evolve when the reactive and diffusive channels compete while remaining compatible with the same energetic ground state in the absence of the external drive.

In this context, we investigate the critical behavior of the antiferromagnetic Ising model with KLS dynamics driven by an external field $E$, while introducing Glauber dynamics with probability $q$, governed solely by temperature. We construct the phase diagram in the $T$ vs. $E$ plane for different values of the competition parameter $q$, and characterize the nature of the resulting phase transitions. To this end, we use Monte Carlo (MC) simulations to improve the resolution of the results previously reported by Leung et al. \cite{PRL1989}, revealing the deformation of the phase-transition line and the evolution of the metastable region as the contribution of the reactive dynamics increases. Furthermore, we identify the system's universality class at selected critical points of the phase diagram.

\section{Model and Methodology\protect\label{sec:Model}}

We use the Ising model \cite{Ising1925,Onsager1944} to describe the interaction energy between spins on a two-dimensional lattice through the Hamiltonian
\begin{equation}
\mathcal{H}=-J\sum_{\langle i,j\rangle}\sigma_i\sigma_j,
\label{eq:H}
\end{equation}
where $\sigma_i=\pm1$ and $\langle i,j\rangle$ denotes nearest-neighbor pairs. We consider an antiferromagnetic coupling and set $J=-1$. This model is equivalent to a lattice-gas representation with occupation variables $n_i=0,1$ and repulsive nearest-neighbor interactions through the transformation $\sigma_i=2n_i-1$. In this representation, the antiferromagnetic ordering of the spin system corresponds to an ordered density configuration of the lattice gas, in which neighboring sites tend to have different occupation states.

The system evolves through the competition between two dynamical processes: (i) a drive-induced, magnetization-conserving exchange mechanism governed by the KLS dynamics~\cite{KLS1983,LeibowitzSpohn1984}; and (ii) a thermally activated, magnetization-nonconserving relaxation mechanism governed by Glauber single-spin-flip dynamics at temperature $T$~\cite{Glauber1963}.

The KLS dynamics~\cite{KLS1983,LeibowitzSpohn1984} is based on two-spin exchange Kawasaki dynamics~\cite{Kawasaki1966a,Kawasaki1966b}, with the exchanges biased by an external drive $E$ applied along the $+\hat{y}$ direction. The drive does not enter the Hamiltonian; instead, it contributes an external work term to the transition rates. Exchanges that transport an up spin ($+1$) along $+\hat{y}$ (equivalently, a down spin along $-\hat{y}$) are favored, whereas moves against the field are suppressed. This directional bias breaks detailed balance and drives the system into a nonequilibrium steady state.

To encode the bias induced by the external drive, we define $\phi_{ij}$ such that $\phi_{ij}=+1$ corresponds to an exchange that moves a $+1$ spin along $+\hat{y}$ (favored), $\phi_{ij}=-1$ corresponds to a move against the field (suppressed), and $\phi_{ij}=0$ denotes a transverse exchange. We adopt the following transition rate for the KLS dynamics,
\begin{equation}
w_{ij\to ji} =
\frac{1-\delta_{\sigma_i,\sigma_j}}
{1+\exp\!\left[\left(\Delta \mathcal{H}_{ij}-\phi_{ij} E\right)/T\right]},
\label{eq:wij}
\end{equation}
where the prefactor $1-\delta_{\sigma_i,\sigma_j}$ excludes null moves, corresponding to exchanges between equal spins, and $\Delta \mathcal{H}_{ij}$ is the energy difference associated with exchanging the spins at sites $i$ and $j$, calculated from Eq.~\eqref{eq:H}.

The single-spin-flip Glauber dynamics~\cite{Glauber1963} is used to describe thermal reactive relaxation through contact with a heat bath at temperature $T$. The corresponding transition rate is given by
\begin{equation}
w_{i\to i^{\prime}} =
\frac{1}{1+\exp\!\left(\Delta \mathcal{H}_{i}/T\right)},
\label{eq:wi}
\end{equation}
where $\Delta \mathcal{H}_{i}$ is the energy difference associated with flipping the spin $\sigma_i$, calculated from Eq.~\eqref{eq:H}. 

The system evolves according to a Markovian process. First, we select an initial state: either the antiferromagnetic ($AF$) ground state or the high-temperature paramagnetic ($P$) state. The temperature $T$, the external drive strength $E$, and the competition probability $q$ are then fixed. At each elementary update, a site $i$ is selected randomly on the square lattice, and a uniformly distributed random number $\xi\in[0,1]$ is generated. If $\xi\leq q$, the Glauber dynamics is applied, with the transition determined solely by the thermal bath and the spin state updated according to the rate given by Eq.~\eqref{eq:wi}. Conversely, if $\xi>q$, the KLS dynamics is applied. In this case, the transition is influenced by both the external drive $E$ and the thermal reservoir, and the spin at site $i$ is exchanged with one of its nearest neighbors selected at random, according to the transition rate given by Eq.~\eqref{eq:wij}. Fig. \ref{fig:schematic} shows a schematic representation of the system.

We repeat the site selection and corresponding update $N=L\times L$ times, defining one Monte Carlo step (MCS). To reach the stationary state, we discard the first $10^6$ MCS as equilibration and subsequently perform measurements over an additional $10^6$ MCS. We obtain the reported quantities by averaging over $100$ independent samples.

The quantities of interest are the staggered magnetization $m_L^{AF}$, the magnetic susceptibility $\chi_L$, and the fourth-order Binder cumulant $U_L$, defined as
\begin{subequations}
\begin{align}
m_L^{AF} &= \frac{1}{N}\left\langle \sum_{i=1}^{N} (-1)^{l+c}\sigma_{i} \right\rangle, \label{eq:mAF} \\
\chi_{L} &= \frac{N}{T} \left[ \left\langle (m_L^{AF})^2 \right\rangle - \left\langle m_L^{AF} \right\rangle^2 \right], \label{eq:sus} \\
U_{L} &= 1 - \frac{\left\langle (m_L^{AF})^4 \right\rangle}{3 \left\langle (m_L^{AF})^2 \right\rangle^2}, \label{eq:binder}
\end{align}
\end{subequations}
where $l$ and $c$ denote the row and column indices, respectively, of site $i$ on the square lattice. In the vicinity of a continuous critical point, these quantities obey the following finite-size scaling relations:
\begin{subequations}
\begin{align}
m_{L}^{AF} &= L^{-\beta/\nu} m_{0}\!\left(L^{1/\nu}\epsilon\right), \label{eq:7a} \\
\chi_{L} &= L^{\gamma/\nu} \chi_{0}\!\left(L^{1/\nu}\epsilon\right), \label{eq:7b} \\
\frac{dU_{L}}{d\Gamma} &=
\frac{L^{1/\nu}}{\Gamma_c}
U_{0}^{\prime}\!\left(L^{1/\nu}\epsilon\right), \label{eq:7c}
\end{align}
\end{subequations}
where $\epsilon=(\Gamma-\Gamma_c)/\Gamma_c$ is the reduced control parameter, with $\Gamma$ denoting the parameter varied across the transition, which may be the temperature $T$, the drive strength $E$, or the competition probability $q$. The remaining control parameters are kept fixed at their corresponding critical values. These finite-size scaling relations let us estimate the critical exponents associated with the order parameter ($\beta$), the susceptibility ($\gamma$), and the correlation length ($\nu$), and characterize the transition's universality class.

\section{Numerical Results and Discussion \protect\label{sec:Results}}

\begin{figure}
\begin{centering}
\begin{centering}
\includegraphics[scale=0.30]{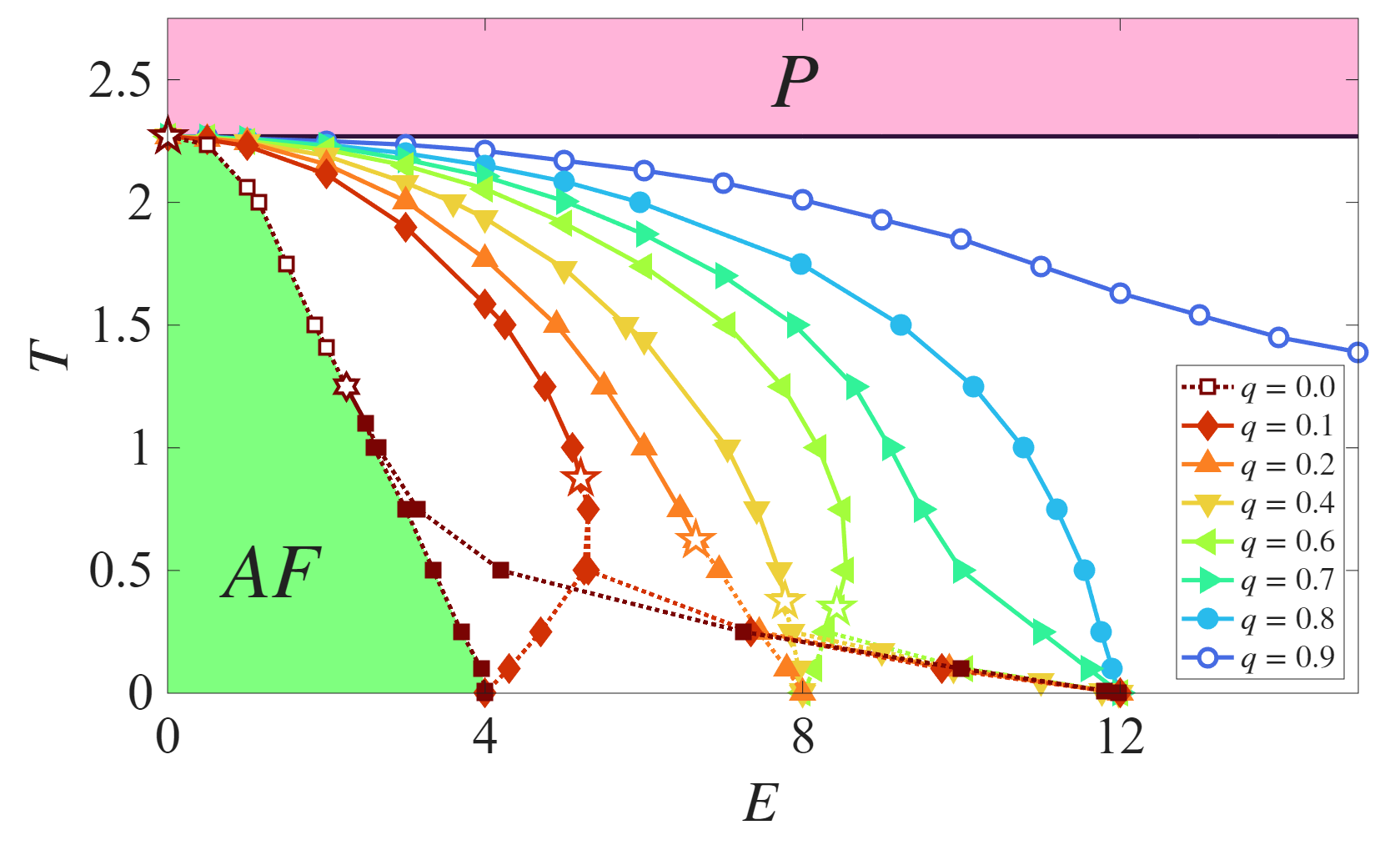}
\end{centering}
\caption{\textcolor{blue}{(Color online)} Phase diagram of the antiferromagnetic Ising model under an external drive $E$, for different values of the competition probability $q$, as indicated in the figure. Lines connecting the data points are for guidance only. Dotted lines connect points associated with first-order phase transitions, whereas solid lines connect points associated with second-order phase transitions. Pentagram symbols indicate tricritical points. The hexagram at $q=0.0$ marks the boundary between the regime exhibiting hysteresis-like behavior and the regime without detectable hysteresis, where evidence of phase coexistence nevertheless persists. The upper solid line represents the phase-transition line without the external drive, corresponding to $q=1.0$. The region labeled $AF$ denotes the antiferromagnetically ordered phase, whereas the region labeled $P$ denotes the disordered phase, for all values of $q$. Error bars are smaller than the symbol sizes.}
\label{fig:diagram}
\end{centering}
\end{figure}

The results presented in this work are based on the phase diagram of the system in the $T$ vs. $E$ plane for different values of the competition probability $q$, as shown in Fig. \ref{fig:diagram}. This diagram reveals a substantial change in the transition behavior when reactive dynamics are introduced into the driven diffusive system. Before addressing the effects of this competition, we first examine the well-established limit $q=0$, in which the system evolves exclusively through KLS dynamics. In their seminal work, Leung \textit{et al.} \cite{PRL1989} investigated the antiferromagnetic Ising model on a square lattice using MC simulations for system sizes up to $L=40$. They reported that the transition temperature decreases as the drive strength $E$ increases, separating the $ AF$-ordered and $ P$-disordered phases. At sufficiently large drive strengths, their simulations revealed metastable behavior that depended on the initial configuration, which they interpreted as evidence of a first-order transition. By contrast, at lower drive strengths and higher temperatures, the hysteresis-like behavior disappeared, and we classified the transition as continuous. The order-parameter probability distributions further supported these classifications. To validate our implementation before introducing the competing dynamics, we first reproduced the results reported in Ref. \cite{PRL1989} and agreed with them for system sizes up to $L=40$. When we extended the simulations to larger lattices, up to $L=256$, we found a more complex picture. At low temperatures and high drive strengths, the dependence on the initial configuration persists, producing distinct transition branches and order-parameter distributions consistent with phase coexistence. More surprisingly, at higher temperatures and lower drive strengths, the hysteresis-like behavior disappears, even though the order-parameter distributions continue to exhibit signatures of coexistence between ordered and disordered states. 

\begin{figure}
\begin{centering}
\begin{centering}
\includegraphics[scale=0.35]{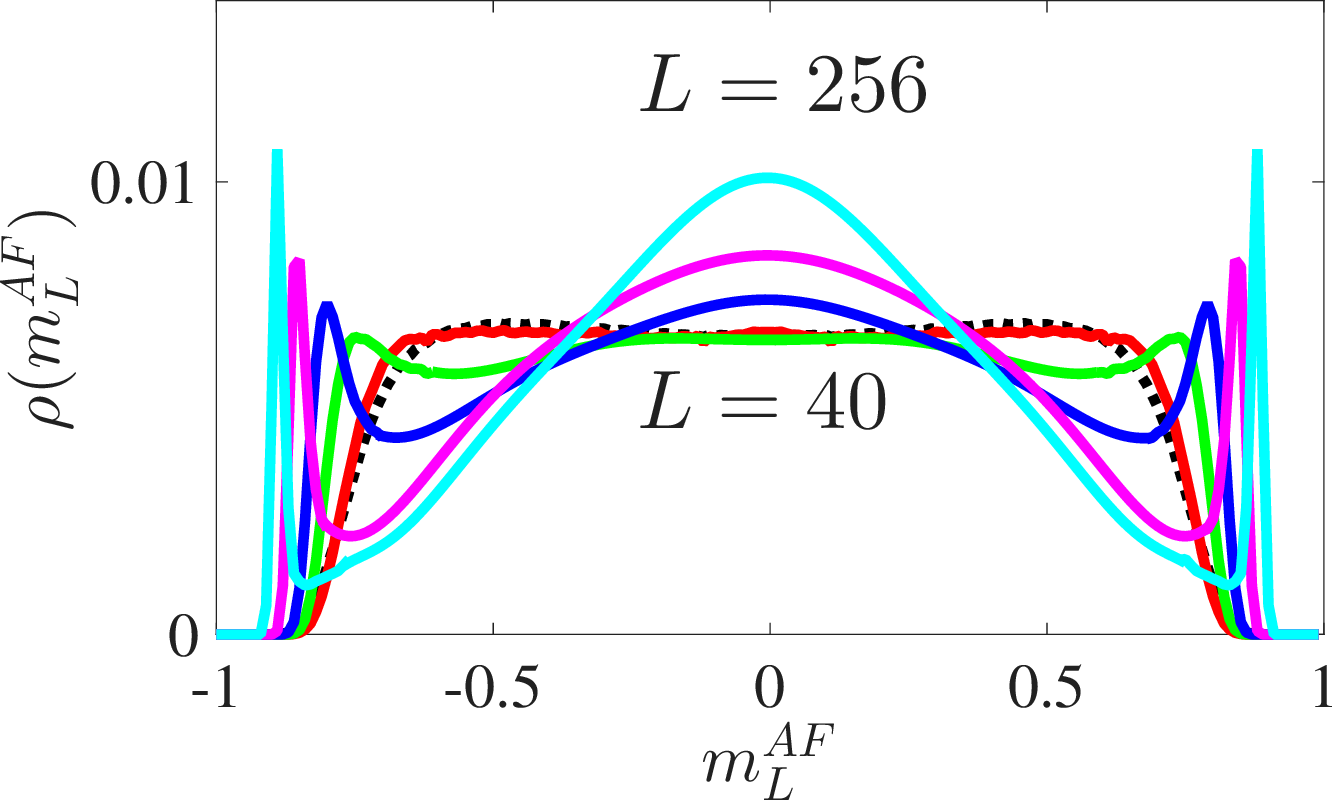}

\hspace{0.5cm}\includegraphics[scale=0.305]{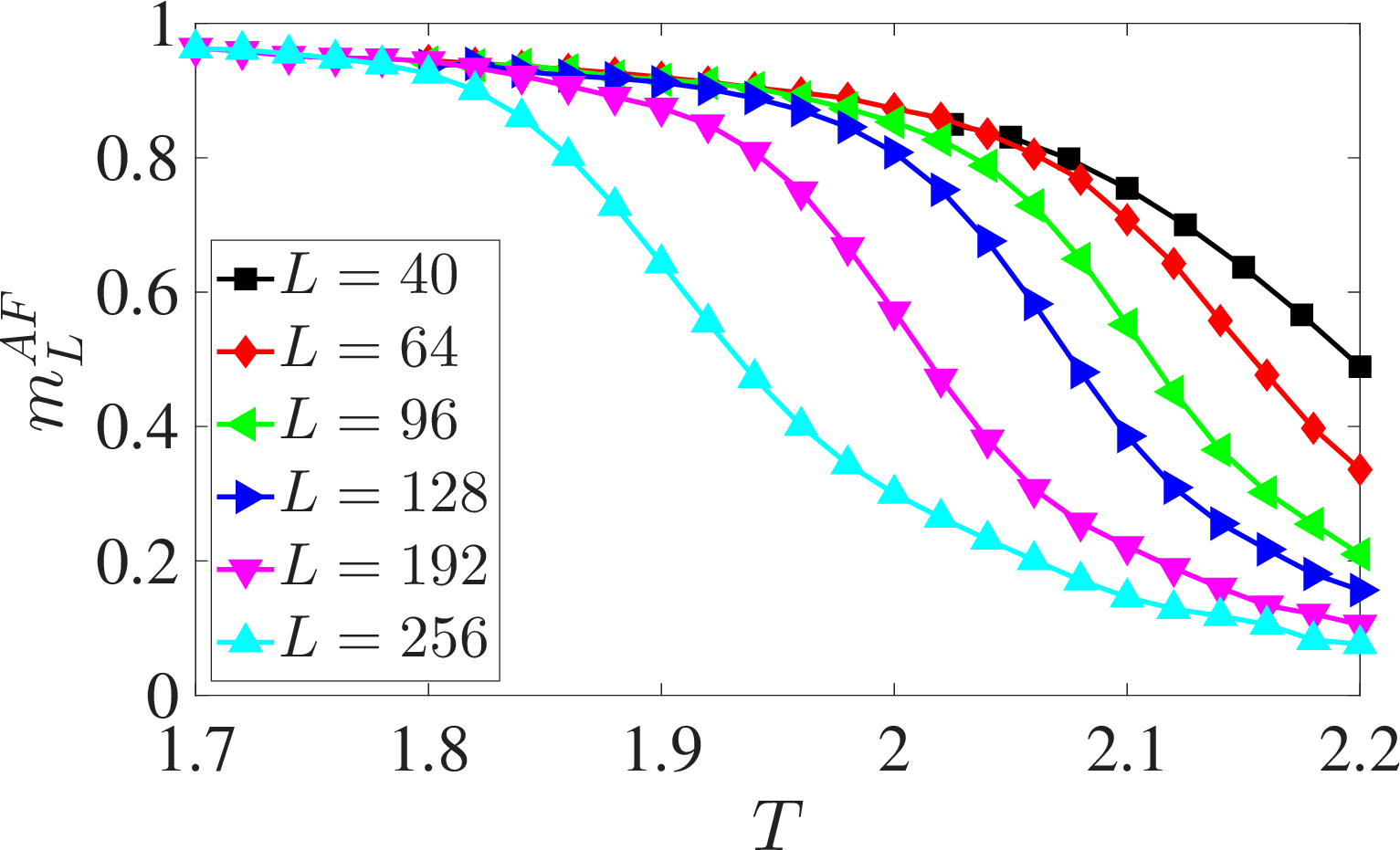}
\end{centering}
\caption{\textcolor{blue}{(Color online)} Top: Probability distributions of the $AF$ order parameter for $q=0$, $E=1.0$, and for lattice sizes $L=40-256$, as shown in figure. For each lattice size, we choose the temperature near the transition. For the smaller lattices ($L=40$ and $64$), the transition region shows an intermediate central peak between the two symmetric peaks associated with the $AF$ ordered phase. For the larger lattices ($L=96-256$), three distinct peaks appear, consistent with the coexistence of the $ AF$-ordered and $P$-disordered phases. The dotted curve corresponds to $L=40$, while the remaining curves correspond to progressively larger lattice sizes, with the most pronounced peaks corresponding to $L=256$. Bottom: $AF$ order parameter $m_L^{AF}$ as a function of temperature $T$ for the same lattice sizes, with $q=0.0$ and $E=1.0$.}
\label{fig:distq0}
\end{centering}
\end{figure}

Fig. \ref{fig:distq0} shows both the order parameter as a function of temperature and its probability distribution at fixed $E=1$. For relatively small lattices ($L\leq 64$), the distributions near the transition do not clearly resolve the coexistence of distinct states, and the observed behavior may appear consistent with a continuous transition. As the system size increases, however, a three-peak structure becomes increasingly apparent: two symmetric peaks associated with the $AF$-ordered states and a central peak near zero associated with the $P$-disordered phase. The growing separation between these peaks, together with the increasingly pronounced minima in the distribution, provides evidence that phase coexistence persists as the system size increases. Notably, this structure is observed for lattices as large as $L=256$, even though the order-parameter curves obtained from antiferromagnetic and paramagnetic initial configurations are indistinguishable within the resolution of our simulations. These findings suggest that the disappearance of hysteresis does not necessarily coincide with the disappearance of signatures of phase coexistence. In particular, our results indicate two distinct regimes in the driven antiferromagnetic Ising model: one at low temperatures and high drive strengths, characterized by both initial-condition-dependent hysteresis and phase coexistence, and another at higher temperatures and lower drive strengths, where hysteresis is no longer detected but a multimodal order-parameter distribution persists. The crossover between these regimes is observed around $T\gtrsim 1.25(10)$ and $E\lesssim 2.25(10)$. Upon reducing the drive to zero, the model recovers the equilibrium square-lattice antiferromagnetic Ising limit, with its continuous transition at $T_c=2/\ln(1+\sqrt{2})\simeq 2.269$ for $|J|=1$. The persistence of a three-peak distribution near this limit may indicate a first-order transition.

\begin{figure*}
\begin{centering}
\begin{centering}
\includegraphics[scale=0.35]{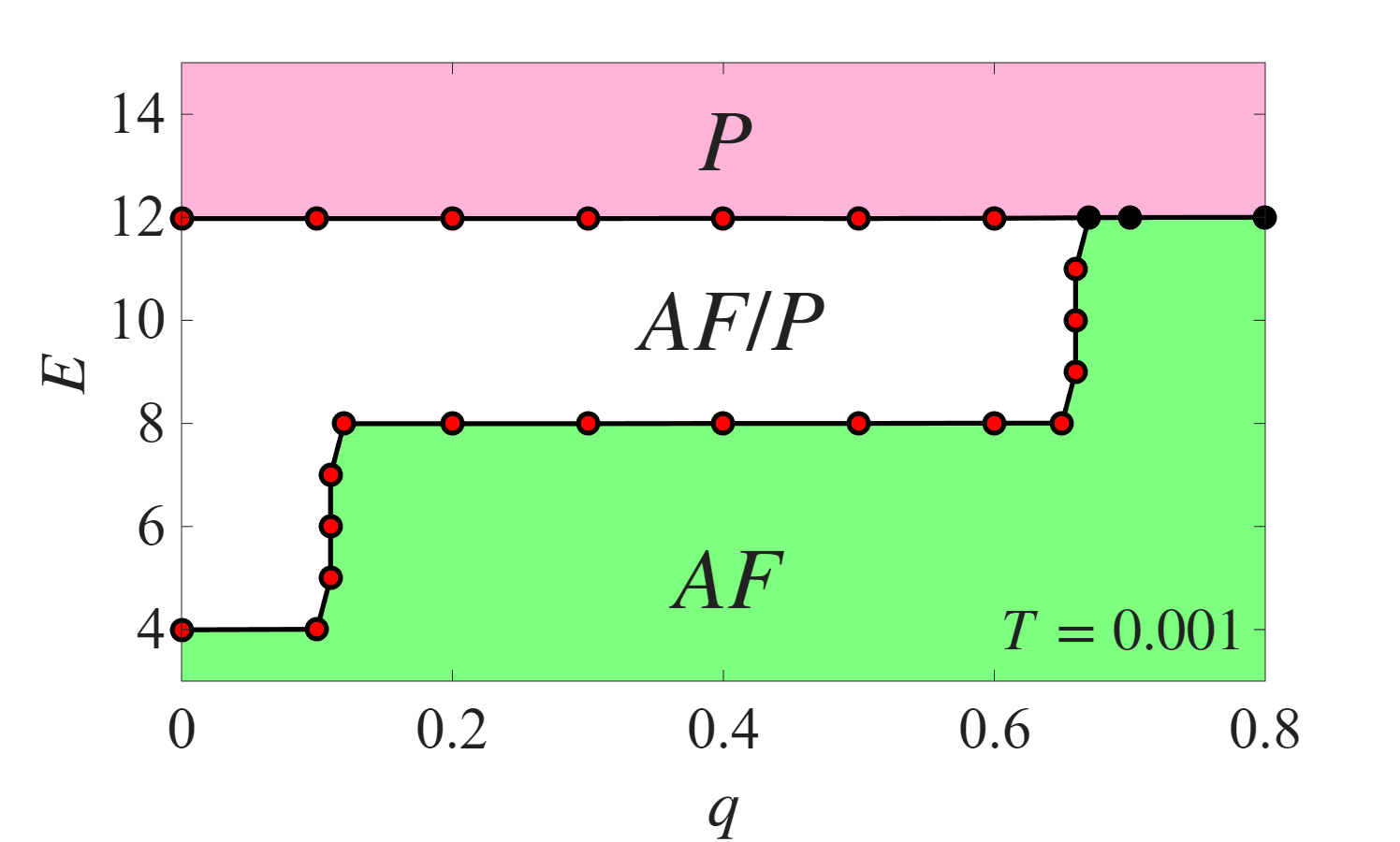}\includegraphics[scale=0.35]{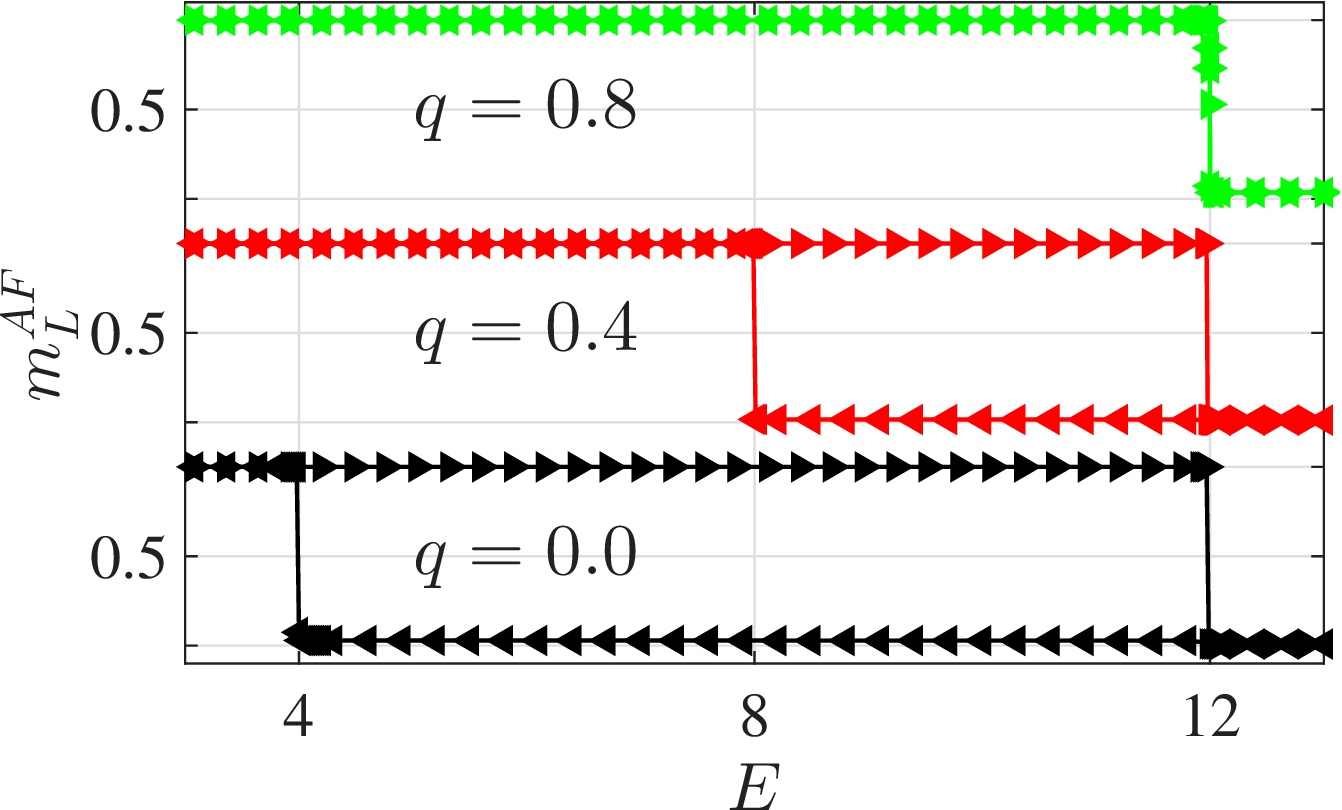}
\end{centering}
\caption{\textcolor{blue}{(Color online)} Left: Metastable region at $T=0.001$ as a function of the competition parameter $q$. At low drive strengths $E$, the system remains in the $AF$-ordered phase. At intermediate values of $E$, a metastable region emerges in which the observed stationary state depends on the initial condition. When initialized in the $AF$-ordered state, the system remains in the $AF$ phase, whereas initialization in the $P$-disordered state leads to the $P$ phase. At sufficiently large values of $E$, only the $P$-disordered phase is observed. Red and black symbols denote first- and second-order phase-transition points, respectively. Right: Order-parameter curves at $T=0.001$ for three values of the competition parameter, $q=0.0$, $0.4$, and $0.8$, illustrating the hysteresis-like behavior that delineates the metastable region. Curves with $\vartriangleleft$ symbols correspond to simulations initialized in the $P$-disordered state, whereas curves with $\vartriangleright$ symbols correspond to simulations initialized in the $AF$-ordered state.}
\label{fig:meta}
\end{centering}
\end{figure*}

As the contribution of the reactive dynamics increases, the low-temperature phase boundaries become increasingly distorted, while the metastability branches exhibit well-defined limiting drive strengths as $T\to0$. These limiting values relate to local spin configurations and the energy changes associated with nearest-neighbor spin exchanges. To understand this behavior, consider a pair of neighboring spins on the square lattice and the six other spins surrounding the pair. For an exchange of the central spins, the energy change associated with the Hamiltonian in Eq. \ref{eq:H} can be written as
\begin{equation}
\Delta\mathcal{H}_{ij}=2J(h_i-h_j),
\label{eq:DE}
\end{equation}
where $h_i$ and $h_j$ are the sums of the three neighbors of sites $i$ and $j$, respectively, excluding the exchanged pair. Since $h_i,h_j\in\{-3,-1,1,3\}$, the possible energy changes are $\Delta\mathcal{H}_{ij}\in\{-12,-8,-4,0,4,8,12\}$. In particular, $\Delta\mathcal{H}_{ij}=-12$ corresponds to an exchange that transforms a locally ferromagnetically aligned configuration into the perfectly $AF$ arrangement, whereas the reverse exchange yields $\Delta\mathcal{H}_{ij}=12$. Thus, the latter process provides an energetic barrier to disrupting the perfectly $AF$-ordered state. According to the KLS transition rate in Eq. \ref{eq:wij}, overcoming this barrier requires a sufficiently strong drive, with $E=12$ corresponding to the largest positive energy change available for this exchange process under the present interaction convention. This provides a microscopic explanation for why the upper metastability branch, obtained from an initially $AF$-ordered configuration, approaches $E=12$ at low temperatures. The lower branch, however, depends on the competition probability $q$, because the reactive single-spin-flip dynamics can modify local configurations independently of particle-conserving exchanges. For small $q$, the drive has a stronger influence on the evolution, and $AF$-order is suppressed for $E\gtrsim4$. As $q$ increases, single-spin flips provide additional pathways for reorganizing the local environment, shifting the lower metastability boundary toward $E\gtrsim8$. The resulting changes in the limiting drive strengths reflect the interplay between local energetic constraints and the relative contributions of the conservative and nonconservative dynamical processes.

To characterize these low-temperature regimes, we constructed the $E$ vs. $q$ diagram at $T=0.001$, together with representative order-parameter curves obtained from different initial configurations, as shown in Fig. \ref{fig:meta}. Because our objective here is to map the metastability branches at very low temperature, rather than to determine critical exponents or establish finite-size scaling at each transition, we use a fixed lattice size $L=128$. This choice provides a computationally tractable system for identifying the observed branches, although their thermodynamic-limit behavior requires a separate finite-size analysis. For $0\leq q\lesssim0.11(1)$, the metastability branches span approximately $4\leq E\leq12$, as illustrated for $q=0$ and $q=0.1$ in Fig. \ref{fig:diagram}. For $0.11(1)\lesssim q\lesssim0.66(1)$, the lower branch shifts toward $E=8$, while the upper branch remains near $E=12$; examples are shown for $q=0.2$, $0.4$, and $0.6$ in Fig. \ref{fig:diagram}. For $q\gtrsim0.66(1)$, we no longer detect distinct metastability branches under the simulation protocol employed. Nevertheless, for $0.66(1)\lesssim q\lesssim0.83(1)$, the transition observed at $T=0.001$ remains close to $E=12.00(1)$, as illustrated for $q=0.7$ and $0.8$ in Fig. \ref{fig:diagram}. To estimate the upper boundary of this regime, we fixed $E=12$ and $T=0.001$ and varied $q$, starting from the $AF$ configuration. We obtained a transition between the $P$-disordered and $AF$-ordered states at $q=0.83(1)$. Above this value, the drive is no longer sufficient to destroy $AF$-ordering under these conditions, as shown for $q=0.9$. Increasing $q$ further raises the transition temperature until, at $q=1$, the KLS exchange channel is absent, and the system follows pure Glauber dynamics. In this limit, the drive has no effect on the dynamics, and the transition temperature recovers the equilibrium square-lattice Ising value, $T_c=2/\ln(1+\sqrt{2})\simeq2.269$, for $|J|=1$.

\begin{figure}
\begin{centering}
\begin{centering}
\includegraphics[scale=0.16]{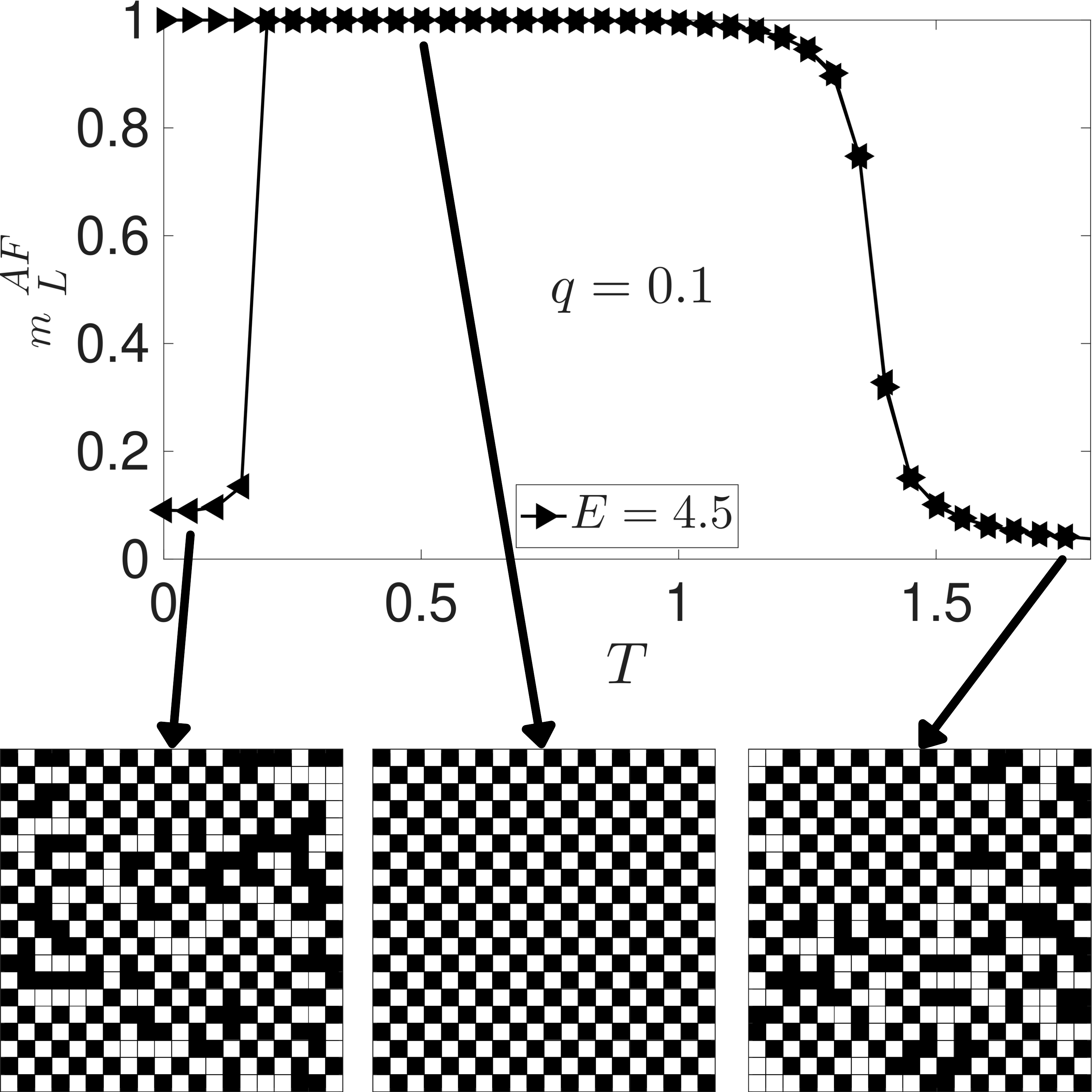}
\includegraphics[scale=0.16]{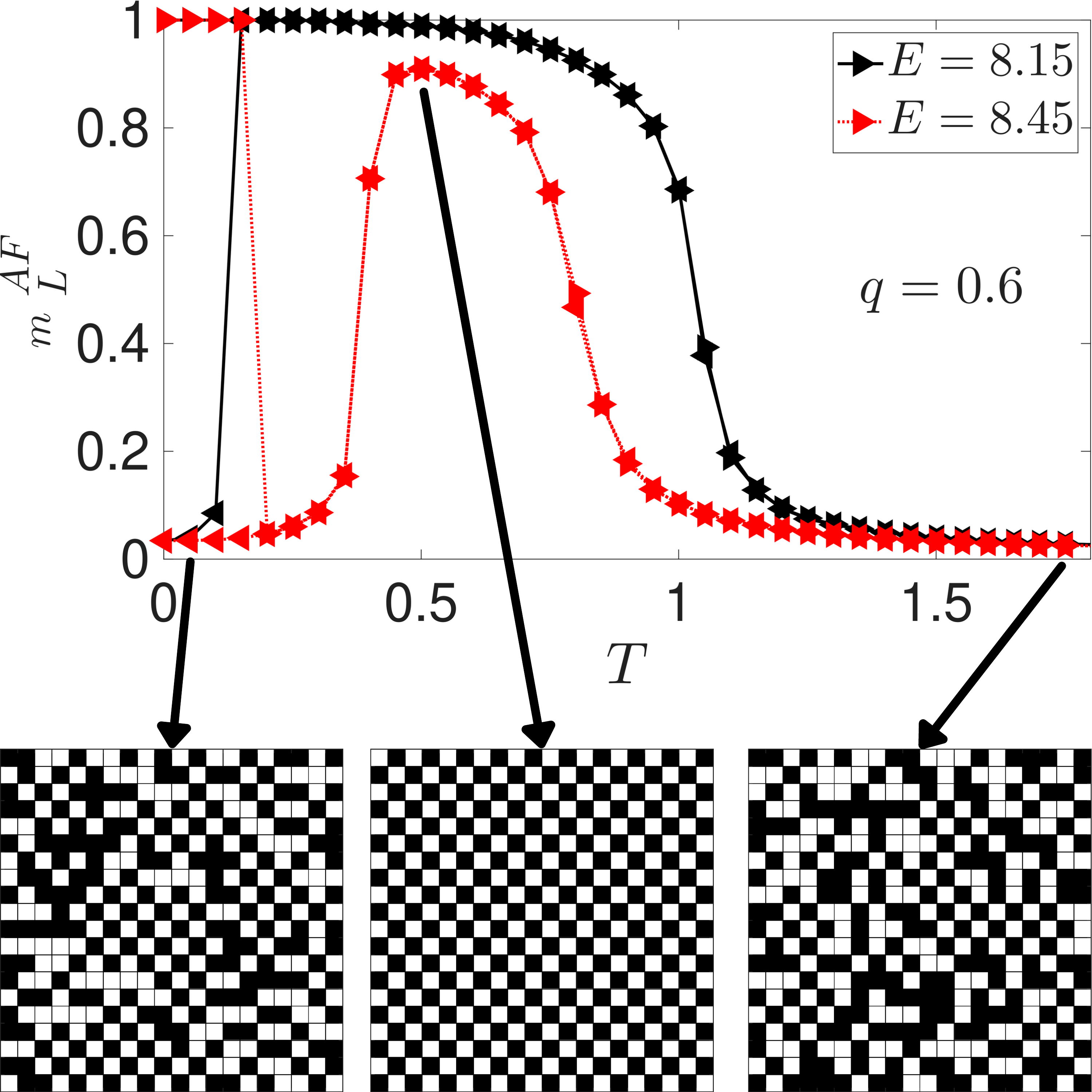}
\end{centering}
\caption{\textcolor{blue}{(Color online)} Order-parameter curves illustrating the reentrant behavior. Curves with $\vartriangleleft$ symbols correspond to simulations initialized in the $P$-disordered phase, whereas curves with $\vartriangleright$ symbols correspond to simulations initialized in the $AF$-ordered phase. The top panel shows results for $q=0.1$ and $E=4.5$, while the bottom panels show results for $q=0.6$ at two drive strengths, $E=8.15$ and $E=8.45$. Snapshots of the system configurations appear below the corresponding curves at the temperatures indicated by the arrows. Error bars are smaller than the symbol sizes.}
\label{fig:reen}
\end{centering}
\end{figure}

Another interesting feature of the phase diagram in Fig. \ref{fig:diagram} is the emergence of reentrant behavior, particularly for $q=0.1$ and $q=0.6$, whose phase boundaries lie close to the regimes where the metastability branches change, and the transitions become continuous, respectively. In these regions, the transition drive strength at intermediate temperatures exceeds its values in both the low-temperature limit and the high-temperature limit, where the system approaches the equilibrium critical temperature $T_c\simeq2.269$ as $E\to0$. This nonmonotonic deformation of the phase boundary allows the system to undergo multiple transitions as the temperature varies at fixed drive strength. In particular, reentrance of the disordered phase occurs when the system follows the sequence $P\to AF\to P$, so that the disordered phase is encountered both before and after an intermediate $AF$-ordered phase. Figure \ref{fig:reen} illustrates this behavior through the temperature dependence of the order parameter for selected values of $E$ at $q=0.1$ and $q=0.6$.

For $q=0.1$ and $E=4.5$, a reentrant sequence is observed when the system is initialized in the  $P$-disordered state. At low temperatures, the system remains disordered; as $T$ increases, it undergoes a discontinuous transition to the $AF$-ordered phase, followed by a continuous transition back to the disordered phase at higher temperatures. When the system is instead initialized in the $AF$ state, the ordered phase persists up to the continuous transition to $P$, indicating that the low-temperature transition depends on the initial configuration. A similar reentrant sequence occurs for $q=0.6$ at $E=8.15$: starting from $P$, the system first enters the $AF$ phase through a discontinuous transition and then returns to $P$ through a continuous transition as temperature increases.

A more complex scenario occurs for $q=0.6$ at $E=8.45$, where the observed sequence depends more strongly on the initial configuration. Starting from the $AF$-ordered state, the system remains ordered at low temperatures and undergoes a discontinuous transition to $P$ as $T$ increases. Upon further heating, the system returns to the $AF$ phase through a continuous transition, before undergoing a second continuous transition to $P$ at higher temperatures. Thus, the temperature evolution follows the sequence $AF\to P\to AF\to P$, revealing reentrance of both phases. In contrast, when initialized in $P$, the system follows the sequence $P\to AF\to P$, with both transitions appearing continuous in the order-parameter curves. In this case, only the reentrance of the disordered phase is observed along the trajectory obtained from the disordered initial configuration. These results show that introducing reactive Glauber dynamics into the driven KLS system substantially distorts the phase boundaries, producing reentrant phase sequences and, in some parameter regimes, a pronounced dependence on the initial configuration. This behavior highlights the rich interplay between conservative driven diffusion and nonconservative spin-flip dynamics.

\begin{figure}
\begin{centering}
\begin{centering}
\includegraphics[scale=0.28]{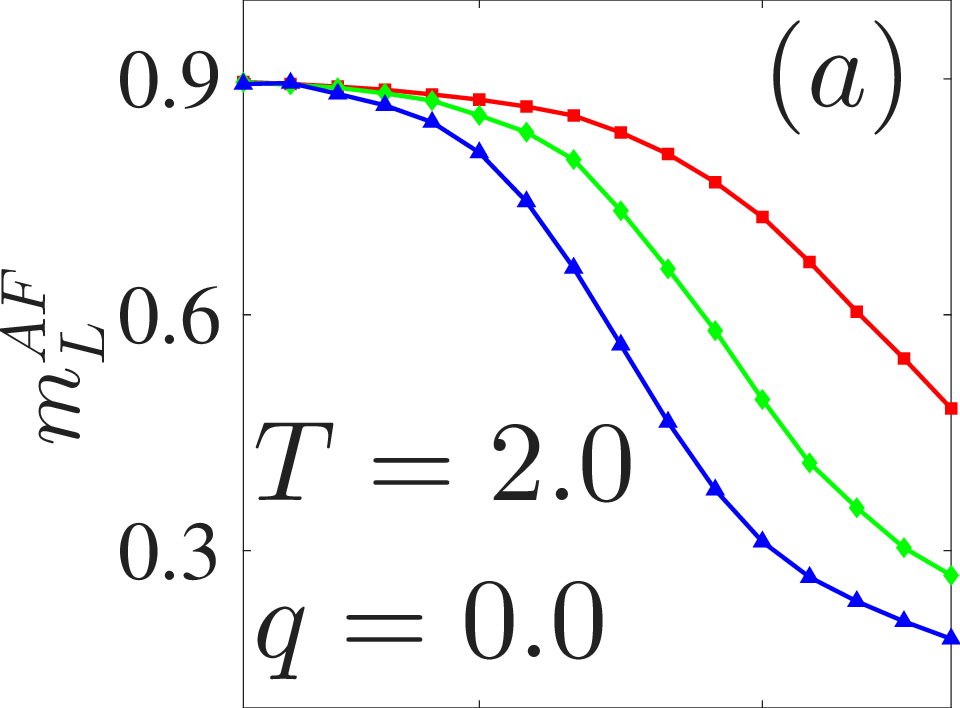}\includegraphics[scale=0.28]{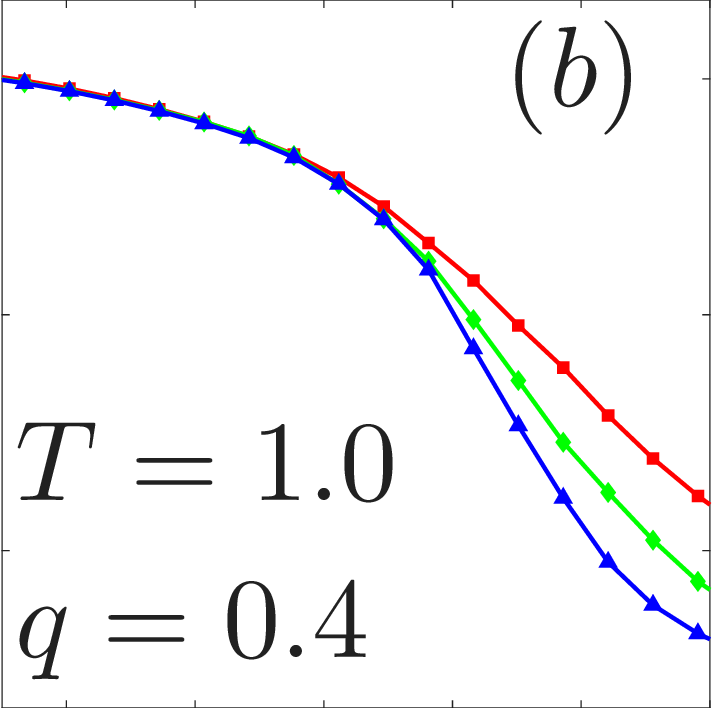}
\includegraphics[scale=0.28]{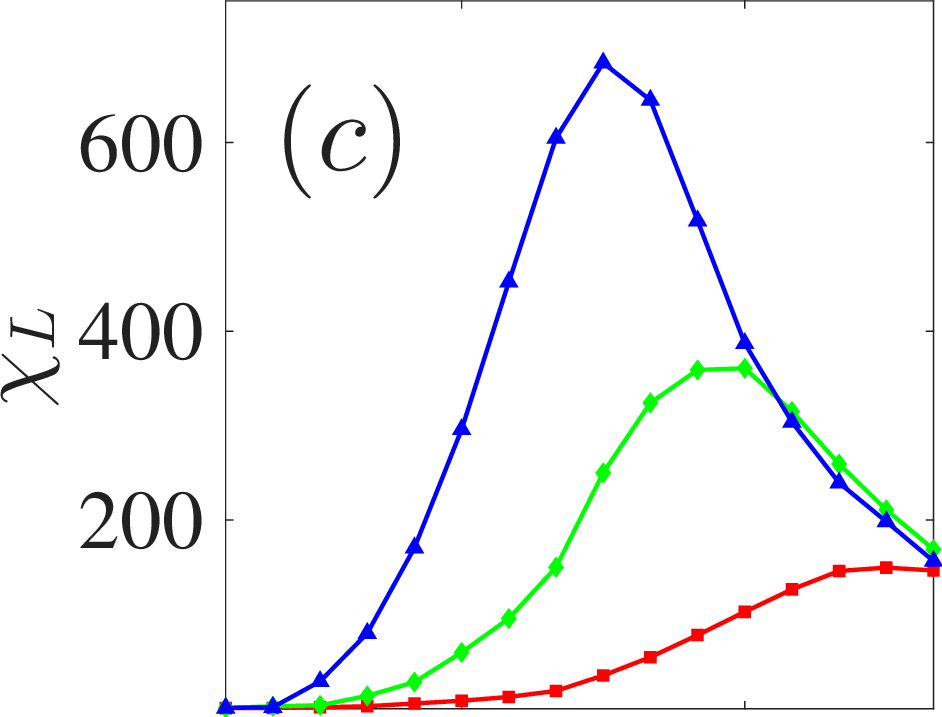}\includegraphics[scale=0.28]{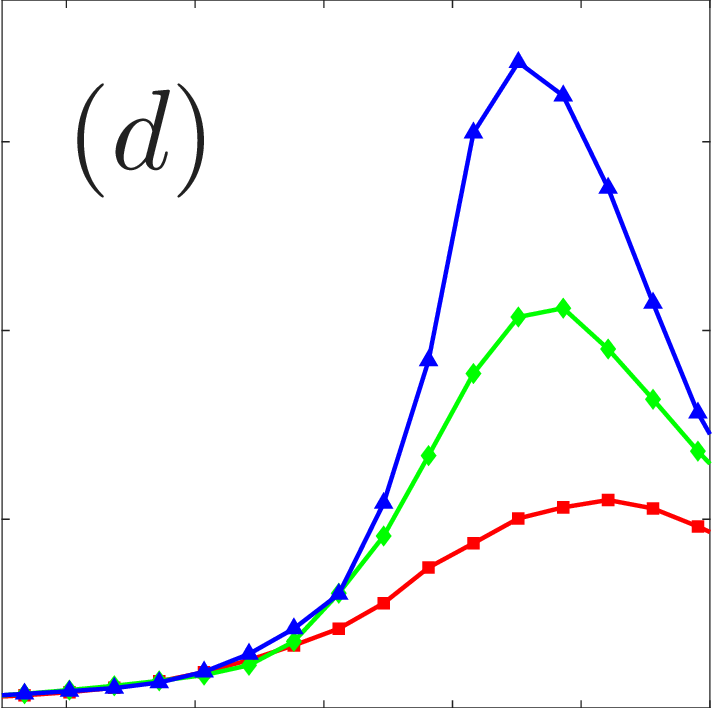}
\includegraphics[scale=0.28]{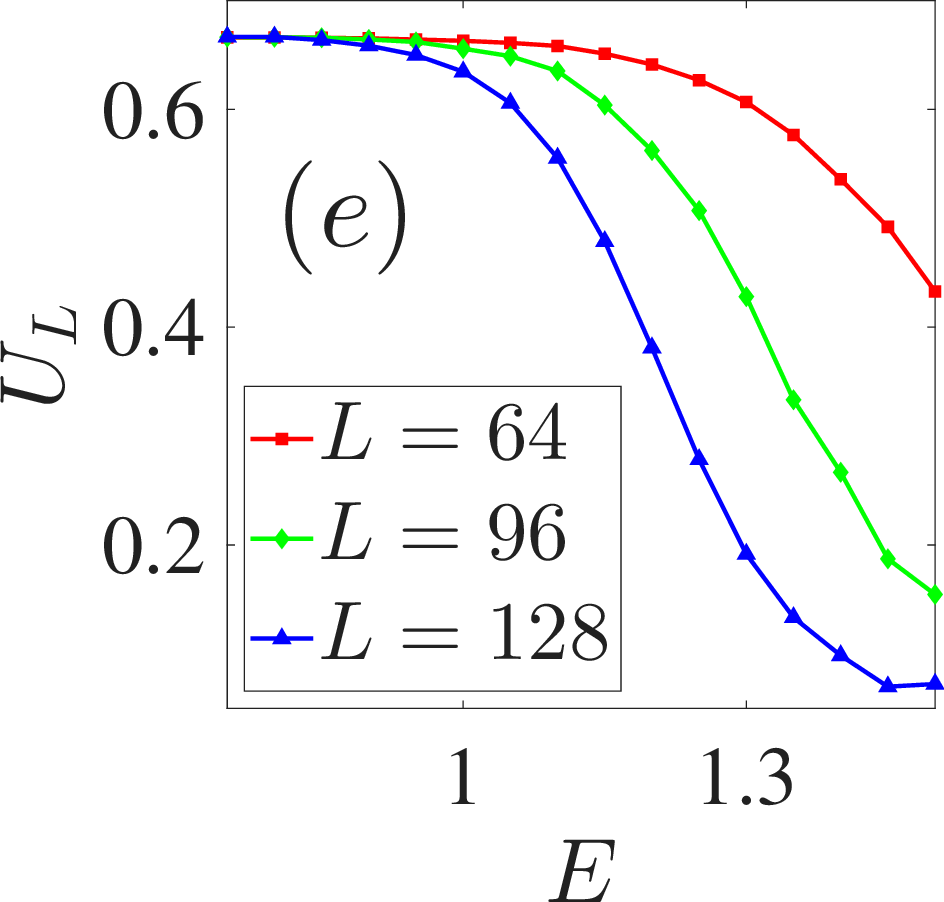}\includegraphics[scale=0.28]{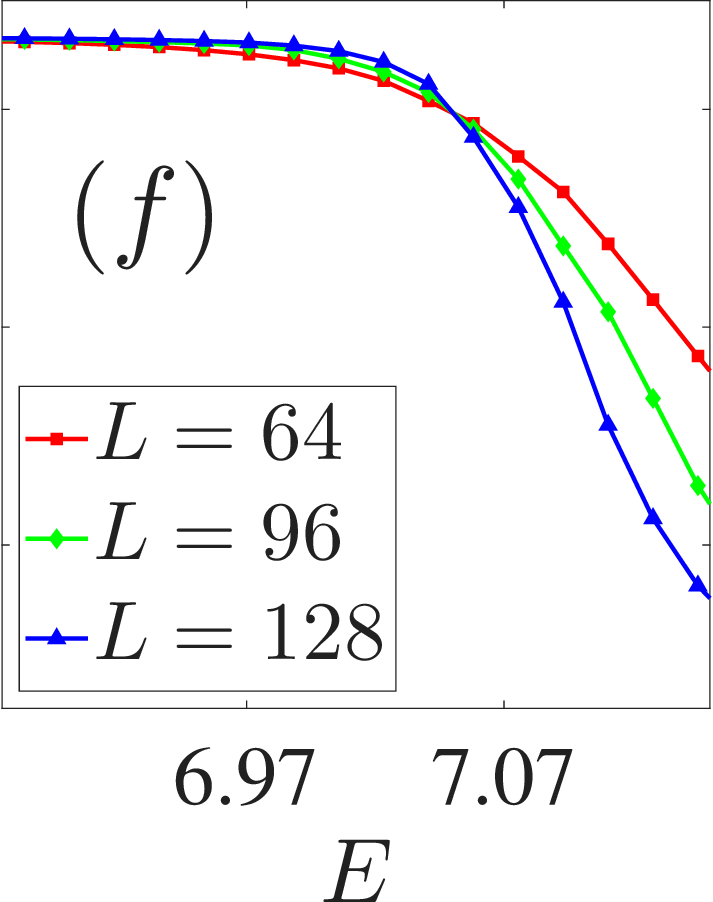}
\end{centering}
\caption{\textcolor{blue}{(Color online)} Quantities of interest in the system: order-parameter $m_L^{AF}$ in panels (a) and (b), susceptibility $\chi_L$ in panels (c) and (d), and Binder cumulant $U_L$ in panels (e) and (f). For clarity, we show only three lattice sizes for each quantity. The left-column panels correspond to $T=2.0$ and $q=0.0$, whereas the right-column panels correspond to $T=1.0$ and $q=0.4$. The $y$-axis is shared by the two panels in each row, while the $x$-axis is shared by the three panels in each column. Error bars are smaller than the symbol sizes.}
\label{fig:curvas}
\end{centering}
\end{figure}

Having described the main features of the phase diagram of the antiferromagnetic Ising model with competing KLS and Glauber dynamics, we now discuss how we characterized the phase transitions and the procedures used to determine the transition points. For $q=0$, corresponding to the purely KLS dynamics, the transition points at $E>0$ associated with discontinuous behavior were estimated from the peak of the magnetic susceptibility, which provides a pseudocritical temperature for a finite system. We used $L=128$, a lattice size that allows us to resolve phase coexistence at $E=1.0$ while keeping the computational cost manageable. To further investigate transitions exhibiting phase coexistence without detectable hysteresis, we analyzed the finite-size scaling of the susceptibility. By definition in Eq. \ref{eq:sus}, phase coexistence between states with distinct order parameters can lead to a volume-dependent susceptibility maximum, $\chi_{\max}\sim L^d$, where $d$ is the spatial dimension. For $E=1$, a log–log fit using data for $L\geq96$, evaluated at the susceptibility maxima associated with the coexistence region, yielded an effective exponent $d_{\mathrm{eff}}=2.05(6)$. This result is consistent with the expected volume scaling in two dimensions and, together with the observed coexistence in the order-parameter distributions, provides additional evidence for a discontinuous transition despite the absence of detectable hysteresis.

As $q$ increases, the phase diagram also shows continuous transitions, for which finite-size scaling provides a systematic way to estimate the critical points and critical exponents. In these cases, the critical temperature was estimated from the crossing of the Binder cumulant curves for different system sizes \cite{binder1981,tsai}, while the critical-exponent ratios were obtained from the scaling relations in Eqs. \ref{eq:7a}–\ref{eq:7c}. Figure \ref{fig:curvas} compares a transition without detectable hysteresis at $q=0$ with a continuous transition at $q=0.4$. The order parameter, magnetic susceptibility, and Binder cumulant are shown in Figs. \ref{fig:curvas}(a,b), \ref{fig:curvas}(c,d), and \ref{fig:curvas}(e,f), respectively. The most striking difference is observed in the Binder cumulant: for $q=0.4$, the curves for different system sizes intersect near a common point, providing an estimate of the critical temperature, whereas for $q=0$, the curves exhibit a pronounced size-dependent displacement and do not display a unique crossing. This contrast is consistent with the different finite-size behaviors observed in the two regimes, although the absence of a unique crossing is not, by itself, sufficient to establish a discontinuous transition.

\begin{table}
\caption{Estimates of the critical points associated with the second-order phase transitions, together with estimates of the ratios of the critical exponents, $1/\nu$, $\beta/\nu$, and $\gamma/\nu$. Values without uncertainties correspond to parameters fixed in the simulations, whereas the uncertainties associated with the critical points were estimated from the crossing of the Binder cumulant curves.}

\begin{onehalfspace}
\centering
\begin{tabular*}{\columnwidth}{@{\extracolsep{\fill}}cccccc}

\hline 
$q$ & $T $ & $E$ & $1/\nu$ & $\beta/\nu$ & $\gamma/\nu$
\tabularnewline
\hline 

$0.0$ & $2.269(1)$  & $0.000$  & $1.02(2)$  & $0.126(1)$  & $1.75(1)$
\tabularnewline

$0.4$  & $1.0$  & $7.05(1)$  & $1.01(2)$  & $0.127(2)$  & $1.74(2)$
\tabularnewline

$0.8$  & $0.001$  & $11.9990(1)$  & $1.01(2)$  & $0.123(2)$  & $1.79(6)$
\tabularnewline

$0.9$  & $1.64(1)$  & $12.0$  & $1.00(5)$  & $0.122(3)$  & $1.72(3)$
\tabularnewline

\hline 

\end{tabular*}
\end{onehalfspace}
\label{Tab.1}
\end{table}

Once the critical point has been estimated for a continuous transition, the critical-exponent ratios can be determined from the finite-size scaling of the relevant observables. Specifically, at $\Gamma=\Gamma_c$, the order parameter scales as $m_L^{AF}\sim L^{-\beta/\nu}$, allowing $\beta/\nu$ to be extracted from the slope of a log–log plot of the order parameter against $L$, as given by Eq. \ref{eq:7a}. Similarly, the susceptibility scales as $\chi_L\sim L^{\gamma/\nu}$, yielding $\gamma/\nu$ through Eq. \ref{eq:7b}, while the derivative of the Binder cumulant scales as $\left.\partial U_L/\partial T\right|_{T_c}\sim L^{1/\nu}$, providing an estimate of $1/\nu$ through Eq. \ref{eq:7c}. We calculated these exponent ratios at selected points along the continuous-transition line to assess whether the critical behavior remains consistent across the phase diagram. The resulting estimates, together with the corresponding model parameters and critical points obtained from the Binder-cumulant crossings, are summarized in Table \ref{Tab.1}. Overall, the estimated critical exponent ratios match those of the two-dimensional equilibrium Ising universality class. This finding agrees with the field-theoretical analysis of Leung et al. \cite{PRL1989}, which suggests that, in two dimensions, the external drive $E$ does not affect the model's critical behavior.

In addition to the critical points, the phase diagram exhibits a point separating continuous from discontinuous phase transitions, corresponding to a tricritical point. To estimate its location, we analyzed the order-parameter probability distribution, which helps distinguish first- and second-order transitions. Near a first-order transition, the order-parameter distribution may exhibit three distinct peaks: two symmetric peaks associated with the $AF$-ordered phase and a central peak near zero associated with the disordered phase. This three-peak structure reflects the coexistence of the ordered and disordered phases. In contrast, upon entering the continuous-transition regime, this coexistence structure is no longer resolved. The distribution evolves from two symmetric peaks on the ordered side of the transition to a single central peak on the disordered side, without a clearly distinguishable central peak coexisting with the two antiferromagnetic peaks. The change between these two behaviors provides an estimate of the tricritical point for a given system size. As in the other analyses presented here, we use $L=128$ for this purpose.

\begin{figure}
\begin{centering}
\begin{centering}
\includegraphics[scale=0.45]{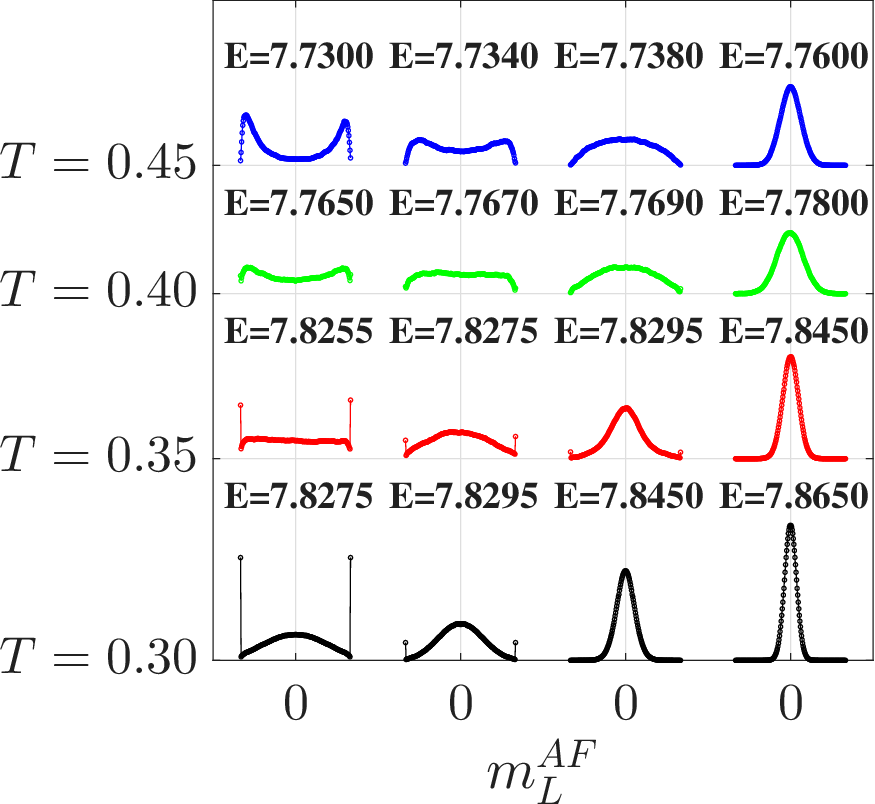}
\end{centering}
\caption{\textcolor{blue}{(Color online)} Probability distributions of the order parameter $m_L^{AF}$ for $q=0.4$. Each row corresponds to a fixed temperature $T$, as indicated on the vertical axis, while the individual distributions within each row correspond to different values of the drive $E$, indicated above each curve. For each temperature, the selected values of $E$ include one point below the transition, one at the transition, and two points above the transition. At $T=0.30$ and $T=0.35$, the distributions exhibit phase coexistence at the transition, as evidenced by the emergence of multiple peaks, indicating a first-order phase transition. In contrast, at $T=0.40$ and $T=0.45$, the distributions evolve continuously through the transition without signatures of phase coexistence, indicating a second-order phase transition. The change between these two regimes locates the tricritical point at $T=0.375\pm0.025$.}
\label{fig:distq0p4}
\end{centering}
\end{figure}

An example of this procedure is shown in Fig. \ref{fig:distq0p4} for $q=0.4$. Near the expected tricritical point, we varied $E$ and examined order-parameter distributions across the transition region to identify the nature of the transition. Between $T=0.35$ and $T=0.40$, we observe a change in the distribution: while the coexistence structure is still discernible at $T=0.35$, it is no longer resolved at $T=0.40$. This change allows us to estimate the tricritical point as $P^{\mathrm{tc}}_{0.4}(T,E)=(0.375(25),\,7.775(80))$. Applying the same procedure to the other values of $q$ considered in the phase diagram yields $P^{\mathrm{tc}}_{0.1}(T,E)=(0.875(25),\,5.2(1))$, $P^{\mathrm{tc}}_{0.2}(T,E)=(0.625(25),\,6.65(20))$, and $P^{\mathrm{tc}}_{0.6}(T,E)=(0.35(25),\,8.4(1))$. These estimates should be understood as finite-size estimates obtained from the change in the order-parameter distributions for $L=128$.

\begin{figure}
\begin{centering}
\begin{centering}
\includegraphics[scale=0.50]{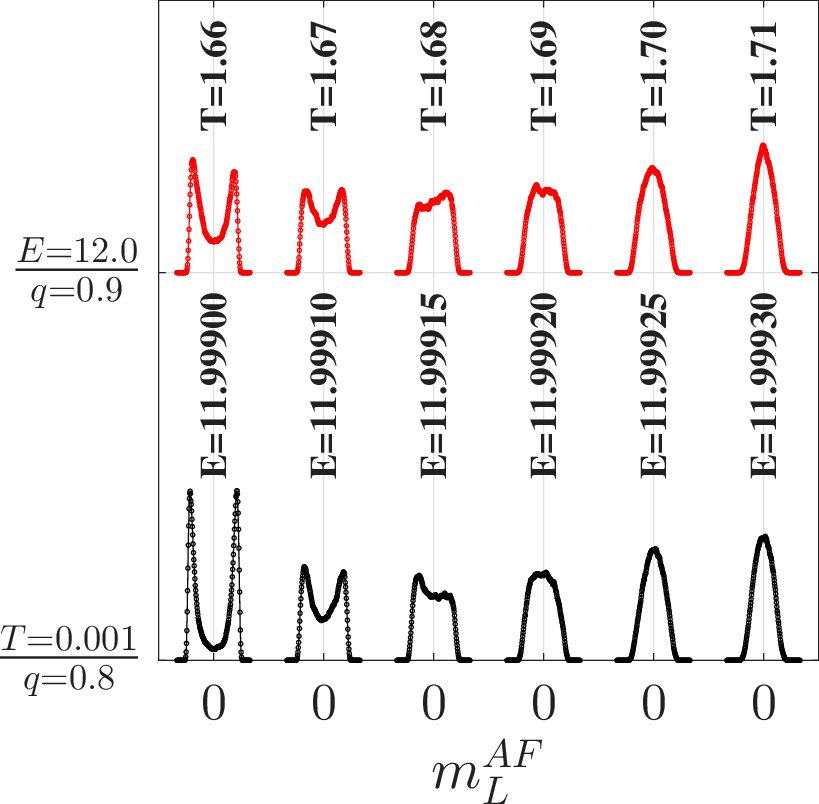}
\end{centering}
\caption{\textcolor{blue}{(Color online)} Probability distributions of the order parameter $m_L^{AF}$ for $q=0.8$ at fixed temperature $T=0.001$, with the drive $E$ varied across the phase transition. The distributions are shown for values of $E$ below, at, and above the transition and exhibit no signatures of phase coexistence, indicating a continuous (second-order) phase transition. The same behavior is observed in the upper row for $q=0.9$ at fixed drive $E=12.0$, where the temperature $T$ is varied across the transition. In this case, the distributions also evolve continuously, with no evidence of phase coexistence, further supporting the second-order nature of the transition.}
\label{fig:distcontinuas}
\end{centering}
\end{figure}

We also analyzed the order-parameter distributions to further characterize the continuous transitions observed at larger values of $q$. Figure \ref{fig:distcontinuas} shows representative results for $q=0.8$ at $T=0.001$, with $E$ varied across the transition, and for $q=0.9$ at $E=12$, with $T$ varied across the transition. These parameter choices probe regions of the phase diagram where discontinuous behavior might otherwise be suspected based on the behavior observed at smaller values of $q$. In both cases, however, the distributions do not exhibit a resolved three-peak coexistence structure. Instead, they evolve continuously from distributions characteristic of the $AF$-ordered phase to a single-peaked distribution centered near zero in the disordered phase. These observations support classifying the corresponding transitions as continuous and are consistent with the finite-size scaling analysis presented above.

\section{Conclusions\protect\label{sec:Conclusions}}

In this work, we investigated the antiferromagnetic Ising model with KLS and Glauber competing dynamics, focusing on the phase diagram as a function of the temperature $T$ and the external drive $E$ for different values of the competition parameter $q$. Our main goal was to understand how introducing nonconservative, thermally activated spin-flip dynamics modifies the phase behavior of a driven diffusive system.

For the purely KLS dynamics ($q=0$), we refined the phase-transition characterization by extending the analysis to larger lattice sizes. In particular, we found evidence of phase coexistence in the low-drive, high-temperature region, even without detectable hysteresis. The coexistence features in the order-parameter distributions, together with the scaling of the susceptibility maximum with system size, are consistent with a first-order phase transition. These results highlight the importance of combining complementary observables to characterize phase transitions in nonequilibrium systems.

Upon introducing Glauber dynamics ($q>0$), we observed a suppression of the low-temperature metastability region and substantial modifications of the phase boundaries. In the limit $T\to0$, the metastability boundaries are closely related to the energy changes associated with local spin configurations and to the modifications of the local spin environment induced by the nonconservative dynamics. As $q$ increases, the metastability structure evolves, eventually giving way to regimes dominated by continuous phase transitions. The resulting deformation of the phase boundaries also gives rise to reentrant behavior, including the sequences $P\to AF\to P$ and $AF\to P\to AF\to P$. These sequences reveal a complex interplay between ordered and disordered phases, with discontinuous transitions exhibiting dependence on the initial state and continuous transitions showing no detectable initial-state dependence under the conditions investigated.

For $0<q\lesssim0.66$, the phase diagram exhibits both first- and second-order transitions, separated by estimated tricritical points identified through changes in the probability distributions of the $AF$-order parameter. For $q\gtrsim0.66$, no distinct metastability region was detected using our simulation protocol. Nevertheless, for values of $q$ up to approximately $0.83$, the external drive can still destroy $AF$-order at low temperatures, with the transition remaining continuous according to our numerical characterization. Beyond this range, the phase boundaries become progressively less sensitive to the drive. In particular, for $q=1$, the dynamics reduces to pure Glauber dynamics, and the external drive no longer affects the system, which recovers the equilibrium antiferromagnetic Ising model.

Finally, finite-size scaling analyses at selected continuous-transition points yielded critical-exponent ratios compatible with those of the two-dimensional equilibrium Ising universality class. This finding agrees with the field-theoretical prediction of Leung et al. \cite{PRL1989} that the external drive does not affect the critical behavior in two dimensions. Overall, our results demonstrate that competition between conservative driven exchanges and nonconservative thermal spin flips can substantially modify phase boundaries, metastability, and reentrant behavior while preserving critical behavior compatible with the equilibrium Ising universality class at the continuous transitions examined here.

\section*{Acknowledgments}

R. A. Dumer was supported by the Coordenação de Aperfeiçoamento de Pessoal de Nível Superior - Brasil (CAPES) - Finance Code 001, and by a PhD Scholarship (CNPq) No. $140141/2024-3$. This work was developed within the scope of i3N under the project UID/50025/2025 and the Associate Laboratory i3N – LA/P/0037/2020, financed by the FCT. 

\bibliography{references.bib}
\end{document}